\pdfoutput=1
\documentclass[twocolumn]{aastex631}

\usepackage{amsmath}
\usepackage{color}
\newcommand{\rv}[1]{#1}
\newcommand{\gr}[1]{#1}
\newcommand{\rf}[1]{#1}
\newcommand{\kms}{km\,s$^{-1}$}
\renewenvironment{acknowledgments}{\par\vskip6pt}{\par\vskip6pt}

\shorttitle{CH$_3^+$ rotational emission in HH 168}
\shortauthors{Neufeld et al.}

\hypersetup{hidelinks}

\begin{document}

\title{First detection of the pure rotational spectrum of CH$_3^+$\\ from JWST/MIRI observations of HH 168}

\author[0000-0001-8341-1646]{David A. Neufeld}
\affiliation{William H. Miller III Department of Physics and Astronomy, Johns Hopkins University, 3400 North Charles Street, Baltimore, MD 21218, USA}
\email{neufeld@jhu.edu}

\author[0000-0003-1665-5709]{Joel D. Green}
\affiliation{Space Telescope Science Institute, 3700 San Martin Drive, Baltimore, MD 21218, USA}

\author[0000-0001-8302-0530]{Dan M. Watson}
\affiliation{Department of Physics and Astronomy, University of Rochester, Rochester, NY 14627, USA}

\author[0000-0003-2027-5020]{Paule Sonnentrucker}
\affiliation{European Space Agency (ESA) Office, Space Telescope Science Institute, 3700 San Martin Drive, Baltimore, MD 21218, USA}

\begin{abstract}
We report the first detection of the pure rotational spectrum of the methyl cation, CH$_3^+$, in JWST/MIRI observations of the
Herbig--Haro object HH 168. CH$_3^+$ is planar and has no permanent dipole moment, but centrifugal distortion gives the rotating ion a small dipole moment that permits weak ``forbidden'' transitions with $\Delta K = \pm 3$.
We detect 22 lines between 10.8 and 18.5\,$\mu$m \rv{toward knot G}, in two ladders, $(J,K) = {}(J,J{-}3) \to (J,J)$ and
$(J,K) = {}(J,J{-}4) \to (J,J{-}1)$, from levels with $J = 21$--36 (\rv{$E_{\rm u}/k =$} 4000--10{,}300\,K). The wavelengths alone determine the difference between the rotational constants, $B - C$, to $\pm 0.005$\,cm$^{-1}$ and constrain the other
$K$-dependent ground-state constants, from levels far beyond the reach of laboratory spectra. With a distortion dipole of $5.0\times10^{-5}$\,D, the lines require\rv{, averaged over a 3.06\,arcsec$^2$ aperture,}
$1.6\times10^{13}$\,cm$^{-2}$ of CH$_3^+$ in the emitting levels and at least $1.4\times10^9$ excitations\,cm$^{-2}$\,s$^{-1}$ into
levels 0.34--0.89\,eV above the ground state, with no detectable population reaching the $(J,J{-}5)$ and $(J,J{-}6)$ ladders. If
the lines are formation-pumped, CH$_3^+$ must form at least 7.8 times as fast as CH$^+$ forms into its observed rotational levels ($J \geq 18$). The spectrum is absent in archival observations of
disks and a planetary nebula
that show CH$_3^+$ vibrational emissions at 7\,$\mu$m. CH$_3^+$ is the second \rv{molecule} whose forbidden
rotational spectrum has been detected outside the Solar System\rv{, the first being H$_3^+$ in the same source}.
\end{abstract}


\section{Introduction} \label{sec:intro}

The methyl cation, CH$_3^+$, occupies a central place in the ion--neutral chemistry of interstellar carbon
\citep[e.g.,][]{Herbst1973,Black1977}. Formed from C$^+$ by radiative association with H$_2$ or, in warm gas, by hydrogen abstraction through CH$^+$, followed by CH$_2^+$ + H$_2$ $\to$ CH$_3^+$ + H, it reacts only slowly with H$_2$ and therefore
accumulates; its reactions with other species and its dissociative recombination lead on to neutral hydrocarbons and to more complex
organic molecules. Because CH$_3^+$ is planar and has no permanent electric dipole moment, it cannot be observed through an ordinary
rotational spectrum, and it was first detected in space only recently, through its $\nu_2$ and $\nu_4$ vibrational bands near
7\,$\mu$m in the externally irradiated protoplanetary disk d203-506 in Orion \citep{Berne2023,Changala2023}. The same bands have since
been reported in the Orion Bar \citep{Zannese2025}, in the disks of TW Hya \citep{Henning2024} and GM Aur \citep{RomeroMirza2025} and in the planetary nebula NGC 6302
\citep{Bhatt2025}.

A rotating planar ion of $D_{3h}$ symmetry nonetheless acquires a small dipole moment in its molecular plane, because centrifugal
distortion breaks its threefold symmetry \citep{Watson1971}. This distortion dipole, proportional to $J^2$, permits weak ``forbidden''
rotational transitions with $\Delta K = \pm 3$ \citep{Oka2021}. Transitions of this kind have been observed in the
laboratory for methane \citep{Ozier1971} and, with $\Delta K = \pm 3$, for the symmetric tops ammonia \citep{Tanaka1988,Yu2010}, phosphine and arsine (\citealt{Chu1974}; see also \citealt{Oka2021}), and those of methane are seen in the atmospheres of Titan and the giant planets \citep[e.g.,][]{Fletcher2009,Lellouch2014,Lellouch2015}; those of H$_3$O$^+$ can be predicted from its laboratory spectroscopic constants \citep{Yu2009,Oka2021}, but no
calculation, laboratory measurement or astronomical search for those of CH$_3^+$ has been published. We recently detected the
corresponding forbidden rotational spectrum of H$_3^+$ in the shocked molecular gas of HH 168 \citep{NeufeldH3p2026}, together with
rotational emission from CH$^+$ excited by chemical pumping \citep{NeufeldCHp2026}. Here we report that the same spectra contain the
forbidden rotational lines of CH$_3^+$.

\section{Observations and line measurements} \label{sec:obs}

HH 168 lies in Cepheus A West (also known as GGD 37), about 700\,pc away \citep{Moscadelli2009}. Images at high angular resolution show a shocked
bubble outlined by bow shocks that emit in H\,{\sc i} and ionic lines \citep{Hartigan2000}. The high-excitation knots move at
up to $\sim 200$\,\kms, whereas the H$_2$ emission is close to the cloud velocity and arises in slower shocks around the edge of
the fast flow. Our spectra show [Ne\,{\sc iii}] 15.56\,$\mu$m and [Ar\,{\sc iii}] 8.99\,$\mu$m, whose ions require 41 and 28\,eV to form, confirming the presence of fast
($\gtrsim 100$\,\kms) shocks; Spitzer maps of the region also show [O\,{\sc iv}] and [Ne\,{\sc v}], which imply shock speeds above 200\,\kms\ \citep{Green2011}.

The data were obtained with the MIRI Medium Resolution Spectrometer \citep[MRS;][]{Wells2015,Argyriou2023} in JWST GO program 7084
(PI: J.~D.~Green), which covered two fields, G and C, on 2026 August 1, using all three grating settings over the full
4.9--27.9\,$\mu$m range; the field names follow the knots G and C of \citet{Hartigan1985}. Each field was mapped with a mosaic of five overlapping
pointings, each observed with a four-point dither pattern (about 1280\,s per pointing and 6383\,s in total per grating setting), and a dedicated background field was observed with the same settings. We reprocessed
the calibrated exposures with version 3.0.0 of the JWST pipeline and subtracted the background before building the spectral cubes.
The data are available from MAST at \dataset[doi:10.17909/6wh2-6424]{https://doi.org/10.17909/6wh2-6424}.

The line fluxes were measured exactly as for H$_3^+$ and CH$^+$ \citep{NeufeldH3p2026,NeufeldCHp2026}. In each spaxel we fitted a
Gaussian of fixed center and fixed width (measured in each MRS sub-band from bright unblended lines) on a quadratic baseline over
$\pm 5$ FWHM. Lines of other species, other H$_3^+$ lines and the neighboring members of the CH$_3^+$ ladders that fall within the
window were included as additional fixed-center components when they exceeded $3\,\sigma$. The line centers were placed at the H$_2$
S(7) velocity, $-22.7$ and $-25.0$\,\kms\ (barycentric) in G and C, or $-11.5$ and $-13.7$\,\kms\ relative to the local standard of rest. Each map was then smoothed to the 0.87$''$ resolution of the MRS at 23\,$\mu$m and summed over a 3.06\,arcsec$^2$
aperture in each field, chosen on the smoothed S(7) map; the uncertainties follow from the residuals of the same fit to the aperture
spectrum. HD R(9), 86\,\kms\ (about one resolution element) from the $(J,K) = {}(31,28) \to (31,31)$ line, was fitted jointly with it. The wavelengths of the detected CH$_3^+$ lines, from which the spectroscopic constants are derived (Section~\ref{sec:constants}),
were measured separately, from Gaussian fits of free center to the aperture spectra; their uncertainties combine the fit error in quadrature with a
velocity floor of 10\,\kms\ that allows for uncertainties in the wavelength calibration. The extinction correction, $A_V = 3.0$ (G) and 4.1\,mag (C), is that derived from the H$_2$
rotational lines by \citet{NeufeldH3p2026}.

\section{The \texorpdfstring{CH$_3^+$}{CH3+} forbidden rotational spectrum} \label{sec:results}

\subsection{Identification} \label{sec:ident}

A blind search of the HH 168 spectra for lines above $5\,\sigma$ left 57 unidentified features. Fourteen of them, between 11 and
18\,$\mu$m, form two regular ladders with spacings that decrease slowly from $\approx 27$ to $\approx 25$\,cm$^{-1}$. This pattern
is that of $\Delta J = 0$, $\Delta K = 3$ transitions of an oblate symmetric-top ion. For a line $(J,K_{\rm u}) \to (J,K_{\rm u}+3)$ the wavenumber
is $\tilde\nu \approx 3(B-C)(2K_{\rm u}+3)$, where $B$ and $C$ are the rotational constants for rotation about axes perpendicular and parallel to the symmetry axis, so successive members along a ladder of fixed $J - K$ are separated by $6(B-C)$, reduced at
high $J$ by centrifugal distortion; the CH$_3^+$ value of $6(B-C) = 28.5$\,cm$^{-1}$ \citep{Changala2023} matches the observed
spacing. The two ladders are $(J,K) = {}(J,J{-}3) \to (J,J)$ and $(J,K) = {}(J,J{-}4) \to (J,J{-}1)$, which end on the two lowest-energy levels of each $J$,
$(J,J)$ and $(J,J{-}1)$; these levels are metastable for $J \geq 8$, with no radiative decay allowed by the $\Delta K = \pm 3$ selection rule.

\begin{figure*}[t]
\centering\includegraphics[width=\textwidth,height=0.92\textheight,keepaspectratio]{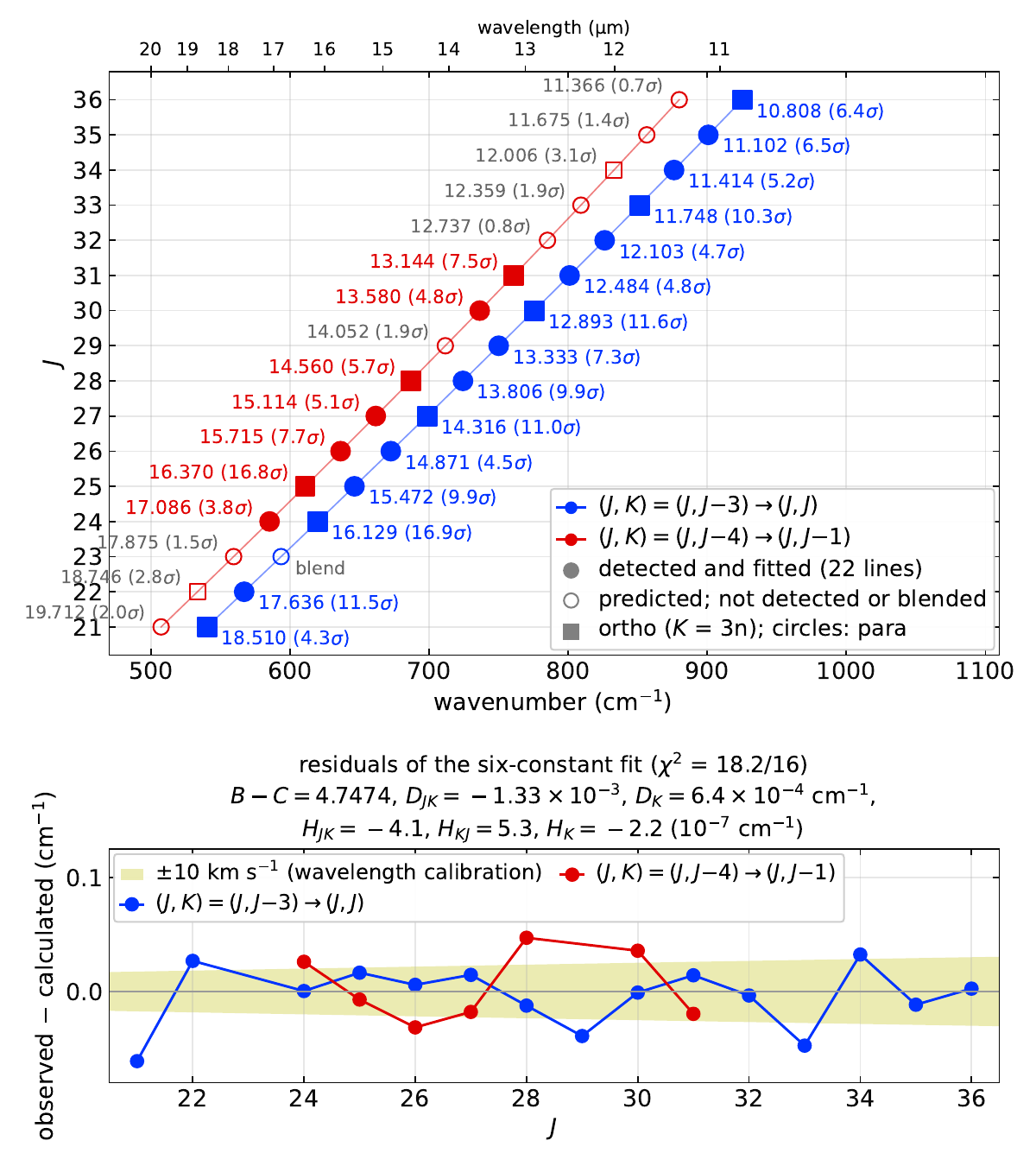}
\caption{Fortrat diagram of the two CH$_3^+$ ladders in HH 168 G (top) and the residuals of the six-constant fit to the measured wavenumbers (bottom). Filled symbols: the 22 fitted lines, labeled with
the measured wavelength ($\mu$m) and S/N; open symbols: predicted positions of lines that are not detected or are blended; squares:
levels with $K = 3n$. The shaded band in the bottom panel corresponds to $\pm 10$\,\kms, the adopted allowance for uncertainties in the wavelength calibration.}\label{fig:fortrat}
\end{figure*}

With the positions predicted by the constants fitted below, we detect 22 lines at more than $3.5\,\sigma$ in field G
(Figure~\ref{fig:lines}; Table~\ref{tab:lines} in Appendix~\ref{app:lines}): 15 in the $(J,J{-}3)$ ladder, from $J = 21$ to 36, and 7 in the $(J,J{-}4)$ ladder, from
$J = 24$ to 31 (the $J = 29$ line is not detected, at $1.9\,\sigma$). The $(J,K) = {}(23,20) \to (23,23)$ line is not resolved from OH and is not used; the $(J,K) = {}(32,28) \to (32,31)$ line, on the wing of [Ni\,{\sc ii}] 12.729\,$\mu$m (offset by about 190\,\kms), from which it is not resolved, is not detected. The lines are
unresolved; we assume that they share the velocity of H$_2$ (Section~\ref{sec:obs}). Ten of the same lines are detected in field C. Figure~\ref{fig:fortrat} shows the two ladders in a Fortrat diagram. We found no
other species in the spectroscopic databases that could produce this pattern. The lines from levels with $K = 3n$, which have twice the nuclear-spin weight,
are systematically stronger than their neighbors. In the blind search, six of the 21 unidentified lines between 540 and 800\,cm$^{-1}$ already form a regular ladder, and four
more a second. To test whether such ladders could arise by chance among unrelated lines, we replaced the 21 unidentified lines by random lists (the same number of lines and wavenumber range,
a minimum separation of 0.25\,cm$^{-1}$) and ran the same search: a ladder of six members appeared in
only 1 of 3000 trials, and none produced two ladders (a 95\% upper limit of $10^{-3}$). This estimate is conservative, because it ignores the other members of the two
ladders, which were found later at the predicted positions. The constants, derived from field G alone, also predict the positions of the
10 lines detected in field C (whose spectra are not shown; mean offset $+6$\,\kms, scatter 15\,\kms). No CH$_3^+$ line of the next two ladders,
$(J,K) = {}(J,J{-}5) \to (J,J{-}2)$ and $(J,K) = {}(J,J{-}6) \to (J,J{-}3)$, is detected at the positions predicted by the joint fit of Appendix~\ref{app:joint} (the $(J,K) = {}(35,29) \to (35,32)$ line coincides with the detected $(J,K) = {}(30,27) \to (30,30)$ line) (Section~\ref{sec:exc}), although the Einstein coefficients of the
$(J,J{-}5)$ ladder are 6--7 times larger than those of the $(J,J{-}3)$ ladder.

\begin{figure*}[t]
\centering\includegraphics[width=\textwidth,height=0.8\textheight,keepaspectratio]{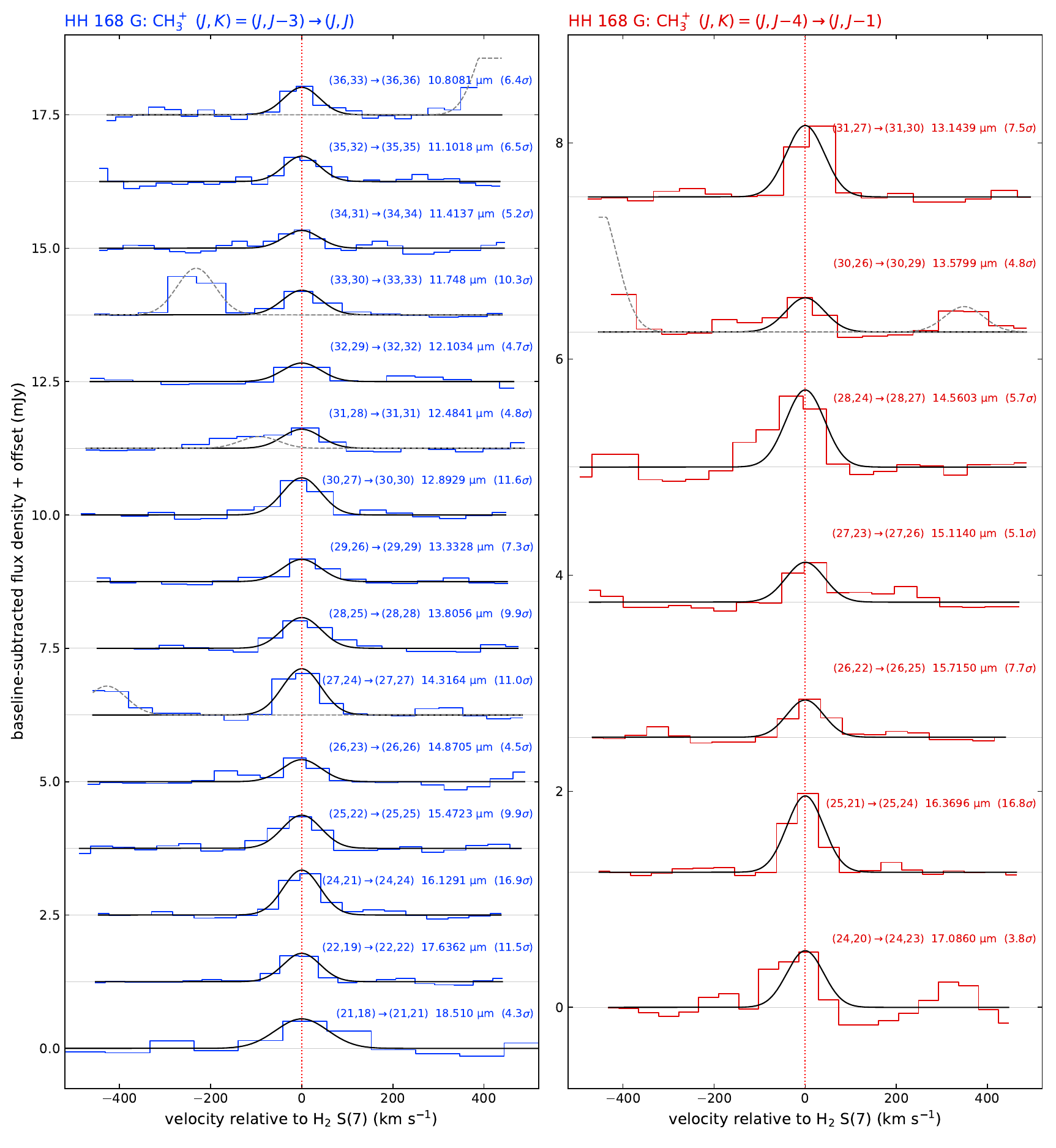}
\caption{Baseline-subtracted aperture spectra of the 22 CH$_3^+$ $\Delta J = 0$, $\Delta K = 3$ lines detected in HH 168 G, for the $(J,K) = {}(J,J{-}3) \to (J,J)$ (left) and $(J,K) = {}(J,J{-}4) \to (J,J{-}1)$ (right) ladders, with the fitted CH$_3^+$ component (black) and neighboring lines (dashed): H$_3^+$ $(J,K) = {}(12,5) \to (11,4)$ at 14.296\,$\mu$m beside $(J,K) = {}(27,24) \to (27,27)$, H$_3^+$ $(J,K) = {}(9,0) \to (8,3)$ at 11.738\,$\mu$m beside $(J,K) = {}(33,30) \to (33,33)$, OH ($N_{\rm u} = 30$) at 10.823\,$\mu$m beside $(J,K) = (36,33) \to (36,36)$, HD R(9) at 12.481\,$\mu$m beside $(J,K) = {}(31,28) \to (31,31)$, and OH ($N_{\rm u} = 22$) at 13.560\,$\mu$m and HD R(8) at 13.596\,$\mu$m beside $(J,K) = {}(30,26) \to (30,29)$. H$_3^+$ levels are labeled $(J,G)$. Each
row is labeled with the transition, the measured rest wavelength (Table~\ref{tab:lines}) and the S/N; the dotted line marks the H$_2$ S(7)
velocity, and stronger features are truncated at the edges of each row.}\label{fig:lines}
\end{figure*}

\begin{figure*}[t]
\centering\includegraphics[width=0.8\textwidth,height=0.6\textheight,keepaspectratio]{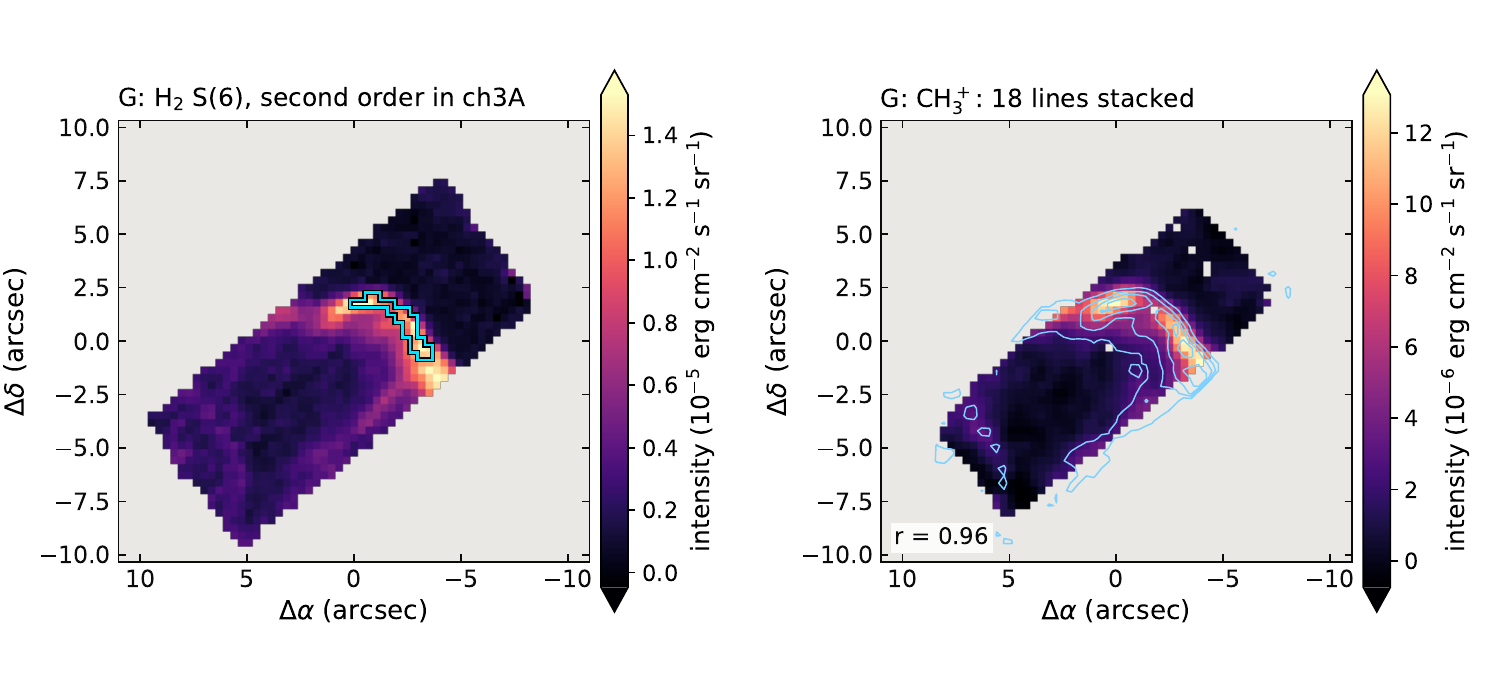}
\caption{H$_2$ S(6) observed in second order in MIRI channel 3A (left; this image carries 1.5\% of the first-order S(6) flux) and the sum of the 18 CH$_3^+$ lines detected in channel 3 (right) in HH 168 G, with H$_2$ contours at 20, 40, 60 and 80\% of the peak; $r$ is the correlation coefficient with the first-order S(6) map, computed over the pixels where the CH$_3^+$ stack has ${\rm S/N} > 3$. The
3.06\,arcsec$^2$ extraction aperture is outlined in the left panel.}\label{fig:maps}
\end{figure*}

\subsection{Spatial distribution} \label{sec:maps}

Figure~\ref{fig:maps} compares the sum of the maps of the 18 detected lines in MIRI channel 3 with H$_2$ S(6). The S(6) map
shown is that of the 12.217\,$\mu$m feature, the second-order image of S(6) that reaches channel 3A through a known spectral leak
\citep{Neufeld2026}. Unlike the first-order line, which is observed in channel 1, this image covers the same field of view as the
CH$_3^+$ lines. The CH$_3^+$ emission traces the bow shock of field G closely: the pixel-to-pixel correlation coefficient with the
first-order S(6) map, over the pixels where the CH$_3^+$ stack has ${\rm S/N} > 3$ and both maps exist, is $r = 0.96$ (a measure of the morphological agreement where CH$_3^+$ is detected), and the ratio CH$_3^+$/S(6) varies by only 0.09\,dex (rms) over the bright part of the shock. The CH$_3^+$ map is
correlated almost as well with that of the H$_3^+$ lines ($r = 0.93$ over the same pixels), but not at all with the ionic and H\,{\sc i} lines
([Ne\,{\sc ii}], [Ne\,{\sc iii}], [Fe\,{\sc ii}], [Ar\,{\sc iii}], [S\,{\sc iii}], H\,{\sc i} 7--6; $-0.13 \le r \le 0.02$). CH$_3^+$
therefore resides in the warm shocked molecular gas, not in the ionized gas of the fast shocks.

\newpage
\subsection{Spectroscopic constants} \label{sec:constants}

\begin{figure*}[t]
\centering\includegraphics[width=\textwidth,height=0.75\textheight,keepaspectratio]{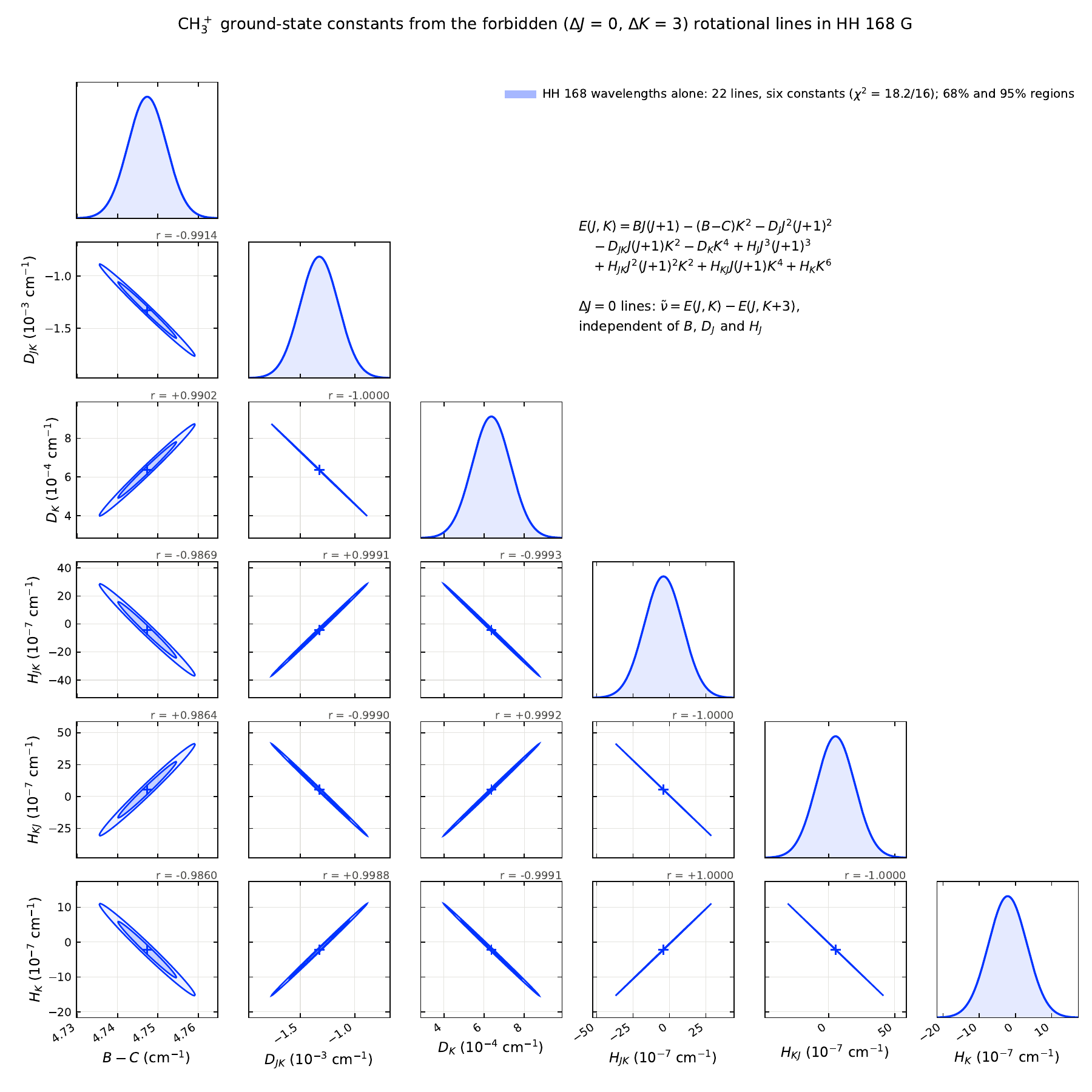}
\caption{CH$_3^+$ ground-state constants determined from the HH 168 G wavelengths alone (68\% and 95\% regions).\rv{ In the three panels that pair two sextic constants, the 95\% regions are so elongated (axis ratios 400--900) that the origin appears to lie inside them; it does not ($\Delta\chi^2 = 138$--190 for setting any two sextic constants to zero), although each one alone is consistent with zero (0.3--0.4\,$\sigma$).}}\label{fig:corner}
\end{figure*}

For $\Delta J = 0$ transitions the rotational constant $B$ and the purely $J$-dependent distortion terms cancel, and the measured
wavenumbers depend only on the $K$-dependent constants. A fit of the 22 wavelengths with
\begin{equation}
\begin{split}
\tilde\nu = {} & (B-C)\,(K_{\rm l}^2-K_{\rm u}^2) + D_{JK}\,x\,(K_{\rm l}^2-K_{\rm u}^2) \\
& + D_K\,(K_{\rm l}^4-K_{\rm u}^4) - H_{JK}\,x^2\,(K_{\rm l}^2-K_{\rm u}^2) \\
& - H_{KJ}\,x\,(K_{\rm l}^4-K_{\rm u}^4) - H_K\,(K_{\rm l}^6-K_{\rm u}^6),
\end{split}
\label{eq:nu}
\end{equation}
where $x = J(J+1)$ and $K_{\rm l} = K_{\rm u} + 3$, with the statistical uncertainty of each wavelength combined in quadrature with a
velocity floor of 10\,\kms\ (to account for uncertainties in the wavelength calibration; $\chi^2 = 18.2$ for 16 degrees of freedom), yields
$B - C = 4.747(5)$\,cm$^{-1}$ from the HH 168 lines alone, where the number in parentheses is the $1\,\sigma$ uncertainty in units of the last digit quoted. The
other five constants are shown in Figure~\ref{fig:corner} and listed in Table~\ref{tab:constants}, together with those of a joint fit with laboratory data (Appendix~\ref{app:joint}). The residuals are shown in the bottom panel of Figure~\ref{fig:fortrat}. The sextic terms are required: without them (three constants),
$\chi^2 = 388$ for 19 degrees of freedom. In all the observed levels $K$ is close to $J$ ($J - K \leq 4$), so the three sextic terms have nearly the same dependence on $J$ and are almost perfectly correlated with one another and with the quartic constants (Figure~\ref{fig:corner}): the HH 168 data alone determine only two combinations of them, and the individual sextic constants are undetermined. Adding an octic term, $L_K K^8$, does not improve the fit ($\Delta\chi^2 = 0.3$)\gr{, but it changes $B - C$ to 4.746(6)\,cm$^{-1}$: like any determination of these constants, ours depends on where the expansion of the energy is truncated, and the values given here apply to Equation~(\ref{eq:nu}), which ends with the sextic terms}.

The levels involved, with $K$ up to 36, lie far beyond those measured in the laboratory
(\citealt{Crofton1985,Crofton1988,Jagod1994}; \citealt{Changala2023,Salomon2026}). The allowed infrared
bands measured in the laboratory do not connect ground-state levels of different $K$ \gr{(all the ground-state combination differences they provide have $\Delta K = 0$)}, so the laboratory values of $C$ and $D_K$ depend
on the treatment of the Coriolis interactions in the excited vibrational states; the forbidden lines measure the $K$ structure of the
ground state directly \citep{Oka2021}. \gr{The $\Delta J = 0$ lines are therefore the only ground-state data that determine $B - C$.} The two kinds of data are therefore complementary: ground-state combination differences from the
infrared bands determine $B$ and the $J$-dependent constants, and the $\Delta J = 0$ lines determine $B - C$ and the $K$-dependent constants; only $D_{JK}$ and the mixed sextic terms enter both. Our value of $B-C$ from the HH 168 lines alone agrees with that inferred by \citet{Changala2023}, 4.74546(16)\,cm$^{-1}$, and
excludes the value derived by \citet{Salomon2026}, 4.7676(14)\,cm$^{-1}$, at the $4.1\,\sigma$ level \gr{($3.8\,\sigma$ if an octic term is added)}.
The joint fit (Appendix~\ref{app:joint}), which adds the laboratory ground-state combination
differences of \citet{Jagod1994} and \citet{Salomon2026}, changes none of these constants by more than $0.2\,\sigma$, also determines $B$ and the purely $J$-dependent constants, and gives the level energies used below.

\subsection{Excitation} \label{sec:exc}

\begin{figure*}[t]
\centering\includegraphics[width=\textwidth]{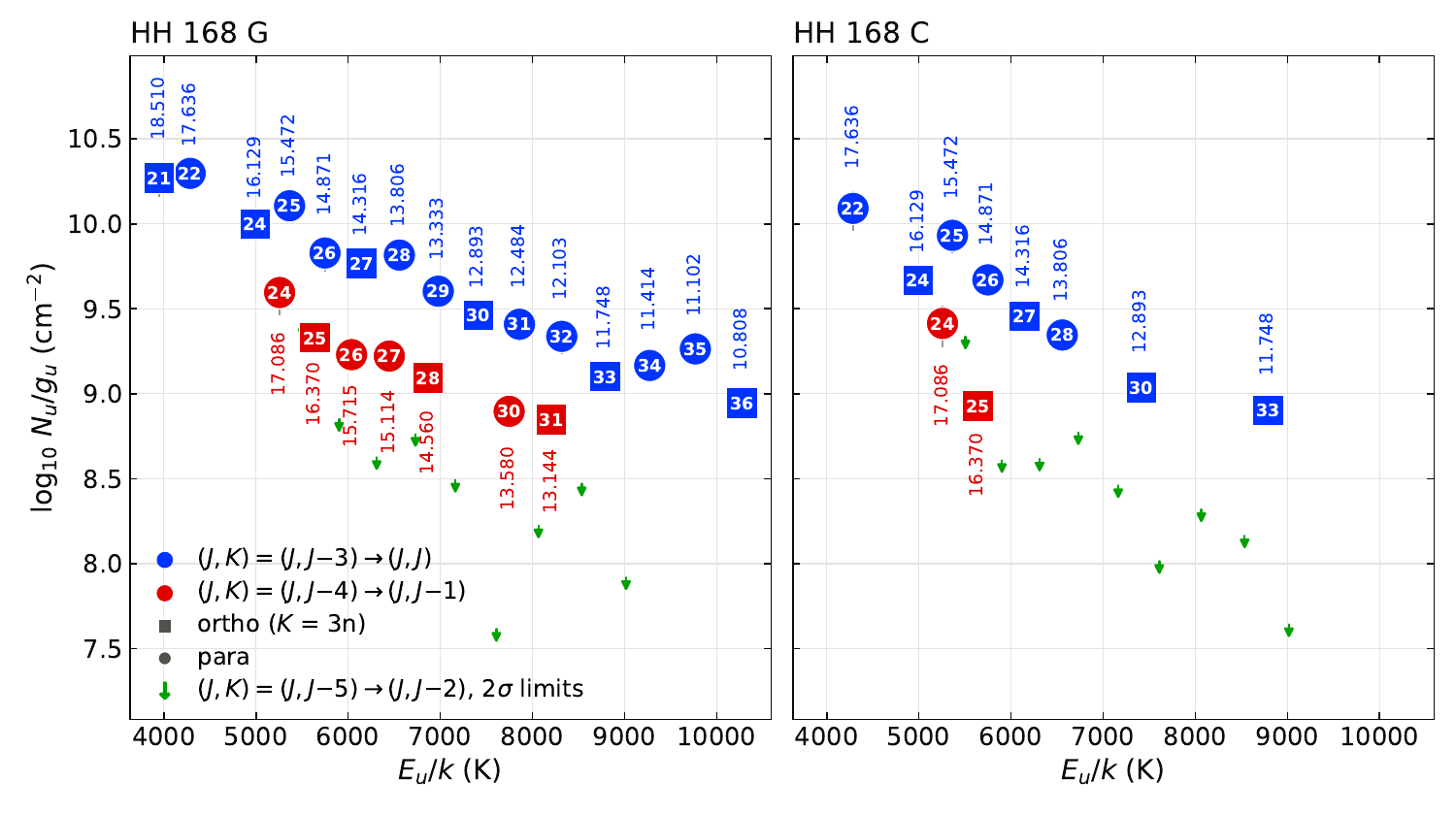}
\caption{Rotation diagram of the CH$_3^+$ forbidden lines in HH 168 G (left) and C (right), extinction-corrected, with $2\,\sigma$ upper limits (the measured flux, if positive, plus $2\,\sigma$) for the $(J,K) = {}(J,J{-}5) \to (J,J{-}2)$ lines
at 13--18.5\,$\mu$m, omitting positions within 150\,\kms\ of a detected line. Numbers inside the symbols give $J$, and the rotated
labels the measured wavelengths ($\mu$m); the column densities scale as $(\theta_x^{xx})^{-2}$. The statistical weights include the nuclear-spin degeneracy, $g_{\rm u} = (2J+1)\,g_{\rm ns}$, with $g_{\rm ns} = 4$ for $K = 3n$ and 2 otherwise.}\label{fig:rotdiagram}
\end{figure*}

The line strengths follow from the distortion dipole $\theta_x^{xx}$ (Appendix~\ref{app:theta}). For $\theta_x^{xx} = 5.0\times10^{-5}$\,D the
Einstein coefficients of the detected lines are $3\times10^{-5}$--$5\times10^{-4}$\,s$^{-1}$, which correspond to critical densities of
$\sim 2\times10^4$--$3\times10^5$\,cm$^{-3}$ for collisions at the Langevin rate \citep{Langevin1905,Gioumousis1958}. Figure~\ref{fig:rotdiagram} shows the extinction-corrected
rotation diagram. The 22 upper levels in G hold a total column density of $1.6\times10^{13}$\,cm$^{-2}$. These lines feed the metastable levels $(J,J)$ and $(J,J{-}1)$, which have no dipole-allowed decay and are not
observed, so $1.6\times10^{13}$\,cm$^{-2}$ is a firm lower limit to the CH$_3^+$ column density for the adopted distortion dipole. A single temperature fitted to
the 22 upper levels, $T_{\rm rot} \approx 2100$\,K, describes the data poorly: the diagram is curved, the $(J,J{-}4)$ ladder lies below the
$(J,J{-}3)$ ladder at the same energy, and the $(J,J{-}5)$ ladder is absent. In terms of the rate at which each upper level is fed
(its population times its total radiative decay rate), the levels with $K = 3n$ are fed 1.5--1.8 times as fast as the others,
close to the factor of 2 expected from their nuclear-spin weights; per unit spin weight, the $(J,J{-}4)$ levels are fed at about
two-thirds of the rate of the $(J,J{-}3)$ levels, and the $(J,J{-}5)$ levels at less than about a tenth ($2\,\sigma$). A thermal
distribution, or one produced by collisions without a strong propensity for small changes of $J$ at fixed $K$, would populate the $(J,J{-}5)$ and
$(J,J{-}6)$ ladders about an order of magnitude above our limits. The excited CH$_3^+$ is therefore confined to $K \geq J - 4$,
close to the metastable ridge $K = J$. If the populations were thermal at 2100\,K, the total CH$_3^+$ column density would be
$5.6\times10^{14}$\,cm$^{-2}$, 36 times that in the observed levels.

The CH$_3^+$ $\nu_2/\nu_4$ band near 7.15\,$\mu$m is also detected in both fields \rf{(4.2\,$\sigma$ in G, 3.9\,$\sigma$ in C). Using the observations of d203-506 \citep{Berne2023} as a template for the vibrational emission, we find that the 22 forbidden
lines carry $1.1 \pm 0.3$ (G) and $0.9 \pm 0.3$ (C) photons per photon in the $\nu_2/\nu_4$ band. Since nearly every ion excited to $\nu_2$ or $\nu_4$ emits a band photon,
this ratio compares the rate at which the high rotational levels are populated with the rate of vibrational excitation.}

\section{Discussion} \label{sec:discussion}

\subsection{What the emission requires} \label{sec:req}

Several conclusions follow from the observations with little or no modeling. First, the 22 lines carry
\rf{a total photon rate $\Phi = \sum_i 4\pi I_i/h\nu_i = (1.41 \pm 0.05)\times10^9$} photons\,cm$^{-2}$\,s$^{-1}$ in \rf{the} field G \rf{aperture}, \rf{carrying} 0.13\% of the energy emitted in the H$_2$ S(1)--S(8) lines\rf{,
where $I_i$ is the extinction-corrected, aperture-averaged intensity of line $i$ and the uncertainty is statistical. The extinction correction raises $\Phi$ by 30\%. Since only the detected
lines are included, $\Phi$ is a lower limit}.
In a steady state, the 22 upper levels, at 0.34--0.89\,eV, must be populated at least that fast, whatever the mechanism. The upper levels also decay through unobserved $\Delta J = \pm 1$ transitions, mostly at 40--80\,$\mu$m, which increase their total decay rate by about 40\%, so the required excitation rate is even higher. These far-infrared lines would be accessible to a future far-infrared mission such as PRIMA. If
each excitation must supply the full energy of the upper level, as in formation pumping or excitation from low-lying levels, this requires at least \rf{$\sum_i (4\pi I_i/h\nu_i)\,E_{{\rm u},i} =$} $1.3\times10^{-3}$\,erg\,cm$^{-2}$\,s$^{-1}$\rf{, where $E_{{\rm u},i}$ is the upper-level energy,}
several times the radiated power (\rf{$\sum_i 4\pi I_i =$} $2.0\times10^{-4}$\,erg\,cm$^{-2}$\,s$^{-1}$), because each photon carries
away only a small part of the energy of its upper level; if instead the upper levels are excited from the metastable levels at similar energies, the
minimum is the radiated power itself. These photon rates are independent of $\theta_x^{xx}$. Second, the column density
in the observed levels, $1.6\times10^{13}$\,cm$^{-2}$ ($\propto (\theta_x^{xx})^{-2}$), is already about $3.8\times10^{-7}$ of the column density
of hot H$_2$ in the aperture ($4.1\times10^{19}$\,cm$^{-2}$, the warmer component of the two-temperature fit to the H$_2$ rotational lines that \citealt{NeufeldH3p2026} used for the extinction), or at least 0.13\% of the gas-phase carbon in that gas
for a carbon abundance of $1.4\times10^{-4}$ relative to H nuclei. Third, the
excitation must favor levels with $K$ close to $J$ (Section~\ref{sec:exc}).

If the levels are excited by inelastic collisions with neutral species, each collision, at no more than the Langevin rate \rf{$k_{\rm L}$}
($1.6\times10^{-9}$ and $2.0\times10^{-9}$\,cm$^3$\,s$^{-1}$ for H$_2$ and H), yields at most about one photon in the observed lines, so that the product of the density and
the CH$_3^+$ column density must exceed \rf{$\Phi/k_{\rm L} =$} $(7$--$9)\times10^{17}$\,cm$^{-5}$.

If instead the lines are produced by formation pumping, each
newly formed CH$_3^+$ ion yields at most one photon in the observed lines, because every radiative cascade crosses at most one of the
observed upper levels before reaching a metastable level. CH$_3^+$ must then be formed at a rate of at least \rf{$\Phi =$} $1.4\times10^9$
\,cm$^{-2}$\,s$^{-1}$, 7.8 times the formation rate of CH$^+$ into levels with $J \geq 18$ derived from its rotational cascade in the same aperture,
and about 2.8 times its total formation rate if the CH$^+$ level distribution is extrapolated to low $J$ \citep{NeufeldCHp2026}. \rf{If CH$_3^+$ is formed only from CH$^+$, each carbon ion must be re-formed as CH$_3^+$ several times, which fast dissociative recombination
makes difficult unless ion--neutral drift is significant. The final step of this sequence, CH$_2^+$ + H$_2$ $\to$ CH$_3^+$ + H,} is exothermic by 0.81\,eV (9400\,K), slightly below the energy of the highest observed level (10{,}300\,K).

\rf{Both mechanisms, collisional excitation and formation pumping,} therefore demand a large abundance or production rate of CH$_3^+$ in hot molecular gas. Since the carbon in CH$_3^+$ enters the chain as C$^+$ or, through C + H$_3^+$ $\to$ CH$^+$ + H$_2$, via H$_3^+$, its production depends on the ionization of that gas, which the H$_3^+$ emission also requires \citep{NeufeldH3p2026}. Far-ultraviolet radiation from the fast, dissociative shocks in HH 168 can ionize carbon (above 11.26\,eV), and extreme-ultraviolet radiation and X-rays can ionize H$_2$. Such photoionization may be critical in explaining the CH$_3^+$ emission. Shock models that follow the formation and excitation of CH$_3^+$ will be presented in a future paper. The source of the emission remains an open problem.

\subsection{Other sources} \label{sec:others}

We searched for the CH$_3^+$ forbidden lines, with the same line positions, in archival MIRI spectra of the disks and the planetary nebula in which the
7\,$\mu$m band has been reported: d203-506 \citep{Berne2023}, TW Hya \citep{Henning2024}, GM Aur
\citep{RomeroMirza2025} and NGC 6302 \citep{Bhatt2025}. None shows them. Relative to the band, the forbidden emission is below
0.10 photons \rf{per photon in the $\nu_2/\nu_4$ band} in d203-506, below 0.25 in GM Aur, below 0.18--0.25 in the inner regions of NGC 6302 and below 0.39 in
TW Hya ($3\,\sigma$), compared with $1.1\pm0.3$ in HH 168 G and $0.9\pm0.3$ in C.

A rotational spectrum carried by a centrifugally induced dipole moment had not been detected outside the Solar System
before that of H$_3^+$ in HH 168 \citep{NeufeldH3p2026}; an early report of methane rotational lines toward Orion \citep{Fox1978} was not confirmed \rv{\citep[see][]{Lacy1991}}, and the first secure detection of interstellar methane was through its
infrared vibrational bands \citep{Lacy1991}.
CH$_3^+$ is the second such molecule, and its astronomical spectrum gives the first direct measurement of its $K$-dependent
ground-state constants, for levels well beyond those measured in the laboratory. HH 168 is well suited to such a detection: its shocks produce bright, warm H$_2$ emission and include fast, ionizing components, while the absence of a protostar within the field keeps the spectrum free of the strong continuum and molecular line forest that confuse protostellar shocks.

\section{Summary} \label{sec:summary}

\begin{enumerate}\setlength{\itemsep}{0pt}\setlength{\parskip}{0pt}
\item We have detected the pure rotational spectrum of CH$_3^+$ in the shocked gas of HH 168 with JWST/MIRI: 22 forbidden
$\Delta J = 0$, $\Delta K = 3$ lines between 10.8 and 18.5\,$\mu$m in field G, and 10 of them in field C.
\item The lines form the $(J,K) = {}(J,J{-}3) \to (J,J)$ and $(J,K) = {}(J,J{-}4) \to (J,J{-}1)$ ladders for $J = 21$--36. Their wavelengths alone determine $B - C = 4.747(5)$\,cm$^{-1}$ and constrain the other
$K$-dependent ground-state constants of CH$_3^+$, for levels with $K$ up to 36, in agreement with \citet{Changala2023}.
\item The CH$_3^+$ emission follows the shocked H$_2$ ($r = 0.96$) and the H$_3^+$ emission, and is unrelated to the ionized gas.
\item With our calculated distortion dipole of $5.0\times10^{-5}$\,D, the lines require $1.6\times10^{13}$\,cm$^{-2}$ of
CH$_3^+$ in the emitting levels (a lower limit to the total column) and at least $1.4\times10^9$ excitations\,cm$^{-2}$\,s$^{-1}$ into levels 0.34--0.89\,eV above the ground
state, with no detectable population in the $(J,J{-}5)$ and $(J,J{-}6)$ ladders. If formation pumping is responsible, CH$_3^+$ must be formed at
least 7.8 times as fast as CH$^+$ forms into $J \geq 18$ (about 2.8 times its total formation rate if the CH$^+$ distribution is extrapolated to low $J$). The excitation mechanism is not yet understood.
\item The CH$_3^+$ forbidden spectrum is absent in archival observations of disks and a
planetary nebula with CH$_3^+$ 7\,$\mu$m emission.
\end{enumerate}

\begin{acknowledgments}
This work is based on observations made with the NASA/ESA/CSA James Webb Space Telescope. The data were obtained from the
Mikulski Archive for Space Telescopes at the Space Telescope Science Institute, which is operated by the Association of
Universities for Research in Astronomy, Inc., under NASA contract NAS 5-03127 for JWST. These observations are associated
with program \#7084; the comparison sources use data from programs \#1282, \#1288, \#1742 and \#2025.
Support for program \#7084 was provided by NASA through grant JWST-GO-07084 from the Space Telescope Science Institute.
D.A.N.\ was supported in part by JWST Theory grant JWST-AR-06829, ``Understanding the rich molecular spectra observed with
NIRSpec and MIRI/MRS toward protostellar outflows.''
\rv{We are grateful to P.~B.~Changala for a careful comparison of our fitted ground-state constants with his
ab initio values, which revealed that the $K = 3$ combination differences in the joint fit were affected by
the neglected $h_3$ term.} \gr{We thank O.~Asvany, S.~Schlemmer and T.~Salomon for several comments that improved the clarity of the paper.}

Use of generative AI: Anthropic's Claude (Fable 5.2 and Opus 5.5, accessed through Claude Code) was used for data analysis,
coding, the quantum-chemical calculations of Appendix~\ref{app:theta}, generating the figures from the data using Matplotlib, and
drafting and revising the manuscript text. The authors
take full responsibility for the content of this paper.
\end{acknowledgments}

\facility{JWST (MIRI)}
\software{JWST pipeline 3.0.0 \citep{Bushouse2026}, PySCF \citep{Sun2018}, Matplotlib \citep{Hunter2007}, NumPy \citep{Harris2020}, Astropy \citep{Astropy2022}}

\clearpage
\appendix

\section{The distortion dipole of \texorpdfstring{CH$_3^+$}{CH3+}} \label{app:theta}

The $\Delta K = \pm 3$ rotational transitions of a planar ion of $D_{3h}$ symmetry are carried by the dipole induced by centrifugal
distortion, $\mu = \theta_x^{xx} J^2$ \citep{Watson1971,Oka2021}. Their Einstein coefficients are \rf{$A = 64\pi^4\tilde\nu^3 S/[3h(2J_{\rm u}+1)]$ (Gaussian electrostatic units), or} $A = 3.136\times10^{-7}\,\tilde\nu^3 S/(2J_{\rm u}+1)$\,s$^{-1}$,
with $\tilde\nu$ in cm$^{-1}$ and \rf{$S$ in D$^2$. The line strength $S = \sum |\langle {\rm u}|\mu_q|{\rm l}\rangle|^2$ is summed over $M_{\rm u}$, $M_{\rm l}$ and $q$; for the observed
$(J, K) \to (J, K+3)$ transitions, with $K$ that of the upper level, it is \citep[Equation~(3b) of][]{Oka2021}
\begin{equation*}
S = \frac{(\theta_x^{xx})^2}{4}\,\frac{2J+1}{J(J+1)}\,(J-K)(J-K-1)(J-K-2)(J+K+1)(J+K+2)(J+K+3).
\end{equation*}}
Because no value of $\theta_x^{xx}$ has been published for CH$_3^+$, we computed it. For rotation about an in-plane axis $x$ through the C atom
and one H nucleus, the centrifugal term $J_x^2/2I_{xx}$ distorts the ion along the three in-plane coordinates $q$ that preserve its
$C_{2v}$ symmetry. To lowest order, $\delta q = -H^{-1} g\, J^2$, where $H$ is the Hessian of the electronic energy and
$g = \partial(1/2I_{xx})/\partial q$, and the induced dipole is $\mu_x = (\partial\mu_x/\partial q)\cdot\delta q$, so that
\begin{equation}
\theta_x^{xx} = -\left(\frac{\partial \mu_x}{\partial q}\right)^{\!\rm T} H^{-1} g .
\label{eq:theta}
\end{equation}
Equation~(\ref{eq:theta}) is equivalent to the normal-coordinate expression of \citet{Watson1971} (Equation~(4) of
\citealt{Oka2021}), with the sum over the degenerate vibrational modes replaced by the inverse of the Hessian.
We obtained $H$ and $\partial\mu_x/\partial q$ from finite differences and finite-field calculations of CCSD(T) energies (all electrons correlated, central differences; PySCF; \citealt{Sun2018})\footnote{\hsize=\textwidth CCSD(T) is coupled-cluster theory with single and double excitations and a perturbative treatment of triple
excitations \citep{Raghavachari1989}. The basis sets are the correlation-consistent polarized valence triple-zeta (cc-pVTZ) and
quadruple-zeta (cc-pVQZ) sets of \citet{Dunning1989}; the prefix ``aug-'' denotes the addition of diffuse functions
\citep{Kendall1992}.}, and $I_{xx}$ and its derivatives from the geometry. The result, $\theta_x^{xx} = (4.81\mbox{--}4.97)\times10^{-5}$\,D for the
cc-pVTZ, aug-cc-pVTZ and cc-pVQZ basis sets, is converged to about 3\%. The same calculation for H$_3^+$ gives $0.90\times10^{-3}$\,D, 7\% below
the value of $0.97\times10^{-3}$\,D implied by the variationally computed $A$ values of the lowest-$J$ ($J_{\rm u} \leq 5$) transitions \citep{Mizus2017} and 17\% below the value of $1.08\times10^{-3}$\,D given by \citet{Oka2021}, as expected
from the neglect of vibrational averaging. We adopt $\theta_x^{xx} = 5.0\times10^{-5}$\,D with a systematic uncertainty of about 20\%, which allows for a
partial cancellation between the contributions of the $\nu_3$ and $\nu_4$ modes, for vibrational averaging (which for H$_3^+$ raises the effective value by 8--20\% above the static one) and for higher-order distortion terms at $J \approx 30$, where the centrifugal displacements reach 6--8\% of the C--H bond length.
Column densities derived from the forbidden lines scale as $(\theta_x^{xx})^{-2}$, so that this allowance corresponds to 0.7--1.6 times the quoted values.

\clearpage
\onecolumngrid
\section{\texorpdfstring{CH$_3^+$}{CH3+} line list} \label{app:lines}

\begin{figure*}[t]
\centering\includegraphics[width=\textwidth]{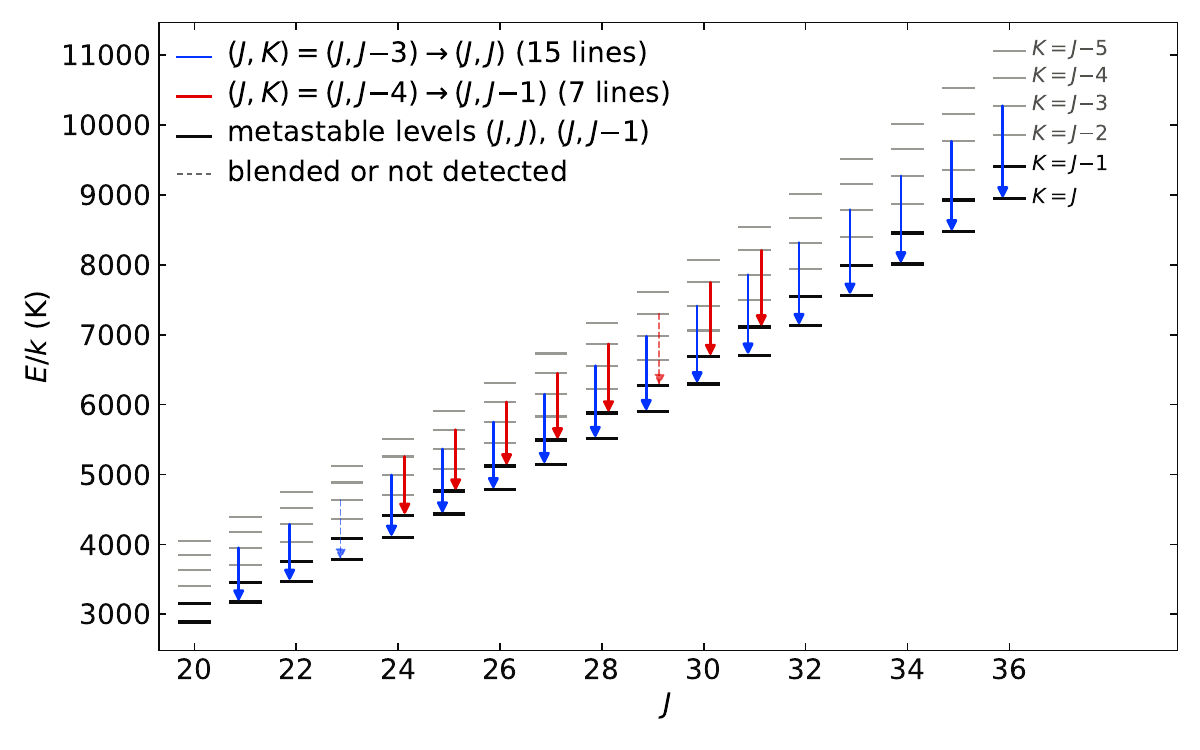}
\caption{Ground-state energy levels of CH$_3^+$ with $K = J$ to $J-5$ for $J = 20$--36, from the joint fit of the laboratory and HH 168 data (Appendix~\ref{app:joint}), and the 22 detected lines: $(J,K) = {}(J,J{-}3) \to (J,J)$ (blue) and $(J,K) = {}(J,J{-}4) \to (J,J{-}1)$ (red). The metastable levels $(J,J)$ and $(J,J{-}1)$ are drawn in black. Dashed arrows: $(J,K) = {}(23,20) \to (23,23)$, blended with OH, and $(J,K) = {}(29,25) \to (29,28)$, not detected.}\label{fig:levels}
\end{figure*}

Figure~\ref{fig:levels} shows the energy levels involved and the detected transitions, which are listed in Table~\ref{tab:lines}.

\startlongtable
\begin{deluxetable}{lccccccc}
\tabletypesize{\footnotesize}
\tablecaption{CH$_3^+$ $\Delta J = 0$, $\Delta K = 3$ lines detected in HH 168 G, with fluxes in G and C\label{tab:lines}}
\tablehead{\colhead{Ladder} & \colhead{$J$} & \colhead{$K_{\rm u} \to K_{\rm l}$} & \colhead{$\lambda$} & \colhead{$E_{\rm u}/k$} & \colhead{$A$} & \colhead{$F_{\rm G}$} & \colhead{$F_{\rm C}$}}
\startdata
$(J,K) = (J,J{-}3)\to(J,J)$ & 21 & 18 $\to$ 21 & 18.510 $\pm$ 0.001 & 3952 & $2.76 \times 10^{-5}$ & 4.3 $\pm$ 1.0 & 1.5 $\pm$ 1.2\tablenotemark{a} \\
 & 22 & 19 $\to$ 22 & 17.6362 $\pm$ 0.0006 & 4286 & $3.37 \times 10^{-5}$ & 3.0 $\pm$ 0.3 & 1.7 $\pm$ 0.5 \\
 & 24 & 21 $\to$ 24 & 16.1291 $\pm$ 0.0006 & \rv{4992} & $4.85 \times 10^{-5}$ & 5.3 $\pm$ 0.3 & 2.3 $\pm$ 0.2 \\
 & 25 & 22 $\to$ 25 & 15.4723 $\pm$ 0.0006 & 5365 & $5.74 \times 10^{-5}$ & 4.3 $\pm$ 0.4 & 2.6 $\pm$ 0.6 \\
 & 26 & 23 $\to$ 26 & 14.8705 $\pm$ 0.0007 & \rv{5749} & $6.76 \times 10^{-5}$ & 3.0 $\pm$ 0.7 & 1.9 $\pm$ 0.4 \\
 & 27 & 24 $\to$ 27 & 14.3164 $\pm$ 0.0005 & \rv{6146} & $7.89 \times 10^{-5}$ & 6.5 $\pm$ 0.6 & 2.9 $\pm$ 0.3 \\
 & 28 & 25 $\to$ 28 & 13.8056 $\pm$ 0.0005 & \rv{6556} & $9.15 \times 10^{-5}$ & 4.4 $\pm$ 0.4 & 1.4 $\pm$ 0.2 \\
 & 29 & 26 $\to$ 29 & 13.3328 $\pm$ 0.0005 & \rv{6978} & $1.06 \times 10^{-4}$ & 3.3 $\pm$ 0.5 & 1.3 $\pm$ 0.5\tablenotemark{a} \\
 & 30 & 27 $\to$ 30 & 12.8929 $\pm$ 0.0005 & \rv{7413} & $1.21 \times 10^{-4}$ & 5.7 $\pm$ 0.5 & 1.9 $\pm$ 0.4 \\
 & 31 & 28 $\to$ 31 & 12.4841 $\pm$ 0.0007 & \rv{7859} & $1.38 \times 10^{-4}$ & 3.0 $\pm$ 0.6 & 1.6 $\pm$ 0.5\tablenotemark{a} \\
 & 32 & 29 $\to$ 32 & 12.1034 $\pm$ 0.0004 & \rv{8318} & $1.57 \times 10^{-4}$ & 3.0 $\pm$ 0.6 & 0.9 $\pm$ 0.5\tablenotemark{a} \\
 & 33 & 30 $\to$ 33 & 11.748 $\pm$ 0.002 & \rv{8789} & $1.77 \times 10^{-4}$ & 4.1 $\pm$ 0.4 & 2.3 $\pm$ 0.4 \\
 & 34 & 31 $\to$ 34 & 11.4137 $\pm$ 0.0005 & \rv{9273} & $2.00 \times 10^{-4}$ & 2.9 $\pm$ 0.5 & 0.9 $\pm$ 0.5\tablenotemark{a} \\
 & 35 & 32 $\to$ 35 & 11.1018 $\pm$ 0.0004 & \rv{9768} & $2.24 \times 10^{-4}$ & 4.2 $\pm$ 0.6 & 1.8 $\pm$ 0.6\tablenotemark{a} \\
 & 36 & 33 $\to$ 36 & 10.8081 $\pm$ 0.0004 & \rv{10275} & $2.50 \times 10^{-4}$ & 4.7 $\pm$ 0.7 & 1.0 $\pm$ 0.7\tablenotemark{a} \\
\hline
$(J,K) = (J,J{-}4)\to(J,J{-}1)$ & 24 & 20 $\to$ 23 & 17.0860 $\pm$ 0.0007 & 5257 & $1.53 \times 10^{-4}$ & 3.1 $\pm$ 0.8 & 1.9 $\pm$ 0.5 \\
 & 25 & 21 $\to$ 24 & 16.3696 $\pm$ 0.0006 & \rv{5641} & $1.82 \times 10^{-4}$ & 4.4 $\pm$ 0.3 & 1.6 $\pm$ 0.2 \\
 & 26 & 22 $\to$ 25 & 15.7150 $\pm$ 0.0006 & 6038 & $2.16 \times 10^{-4}$ & 2.2 $\pm$ 0.3 & 0.7 $\pm$ 0.4\tablenotemark{a} \\
 & 27 & 23 $\to$ 26 & 15.1140 $\pm$ 0.0006 & \rv{6447} & $2.53 \times 10^{-4}$ & 2.6 $\pm$ 0.5 & 1.0 $\pm$ 0.4\tablenotemark{a} \\
 & 28 & 24 $\to$ 27 & 14.5603 $\pm$ 0.0006 & \rv{6868} & $2.95 \times 10^{-4}$ & 5.2 $\pm$ 0.9 & 2.0 $\pm$ 0.7\tablenotemark{a} \\
 & 30 & 26 $\to$ 29 & 13.5799 $\pm$ 0.0006 & \rv{7748} & $3.94 \times 10^{-4}$ & 2.5 $\pm$ 0.5 & 0.9 $\pm$ 0.7\tablenotemark{a} \\
 & 31 & 27 $\to$ 30 & 13.1439 $\pm$ 0.0005 & \rv{8206} & $4.51 \times 10^{-4}$ & 5.3 $\pm$ 0.7 & 1.9 $\pm$ 0.7\tablenotemark{a} \\
\enddata
\tablecomments{$\lambda$: measured rest wavelength ($\mu$m), with an uncertainty combining the fit error and a 10\,\kms\ floor in
quadrature; $E_{\rm u}/k$: upper-level energy (K) relative to the lowest level, $(J,K) = (1,1)$, from the joint fit of the laboratory and HH 168 data (Appendix~\ref{app:joint}); $A$: spontaneous emission coefficient (s$^{-1}$) for $\theta_x^{xx} = 5.0\times10^{-5}$\,D (scaling as $(\theta_x^{xx})^2$); $F_{\rm G}$, $F_{\rm C}$: line fluxes ($10^{-17}$\,erg\,cm$^{-2}$\,s$^{-1}$) in the 3.06\,arcsec$^2$ apertures in HH 168 G and C, not corrected for extinction, measured at the positions predicted by the joint fit (Appendix~\ref{app:joint}). The 10 lines detected in C (${\rm S/N} \geq 3.5$) are $(J,K) = {}(J,J{-}3) \to (J,J)$ for $J = 22$, 24--28, 30 and 33 and $(J,K) = {}(J,J{-}4) \to (J,J{-}1)$ for $J = 24$ and 25. The $(J,K) = {}(33,30) \to (33,33)$ wavelength is less precise because of the neighboring
H$_3^+$ line at 11.738\,$\mu$m.}
\tablenotetext{a}{Below the detection threshold in C (${\rm S/N} < 3.5$).}
\end{deluxetable}

\clearpage
\raggedbottom
\section{\texorpdfstring{Joint fit of the laboratory and HH 168 data}{Joint fit of the laboratory and HH 168 data}} \label{app:joint}
\setcounter{equation}{0}

\begin{figure*}[p]
\centering\includegraphics[width=\textwidth,height=0.9\textheight,keepaspectratio]{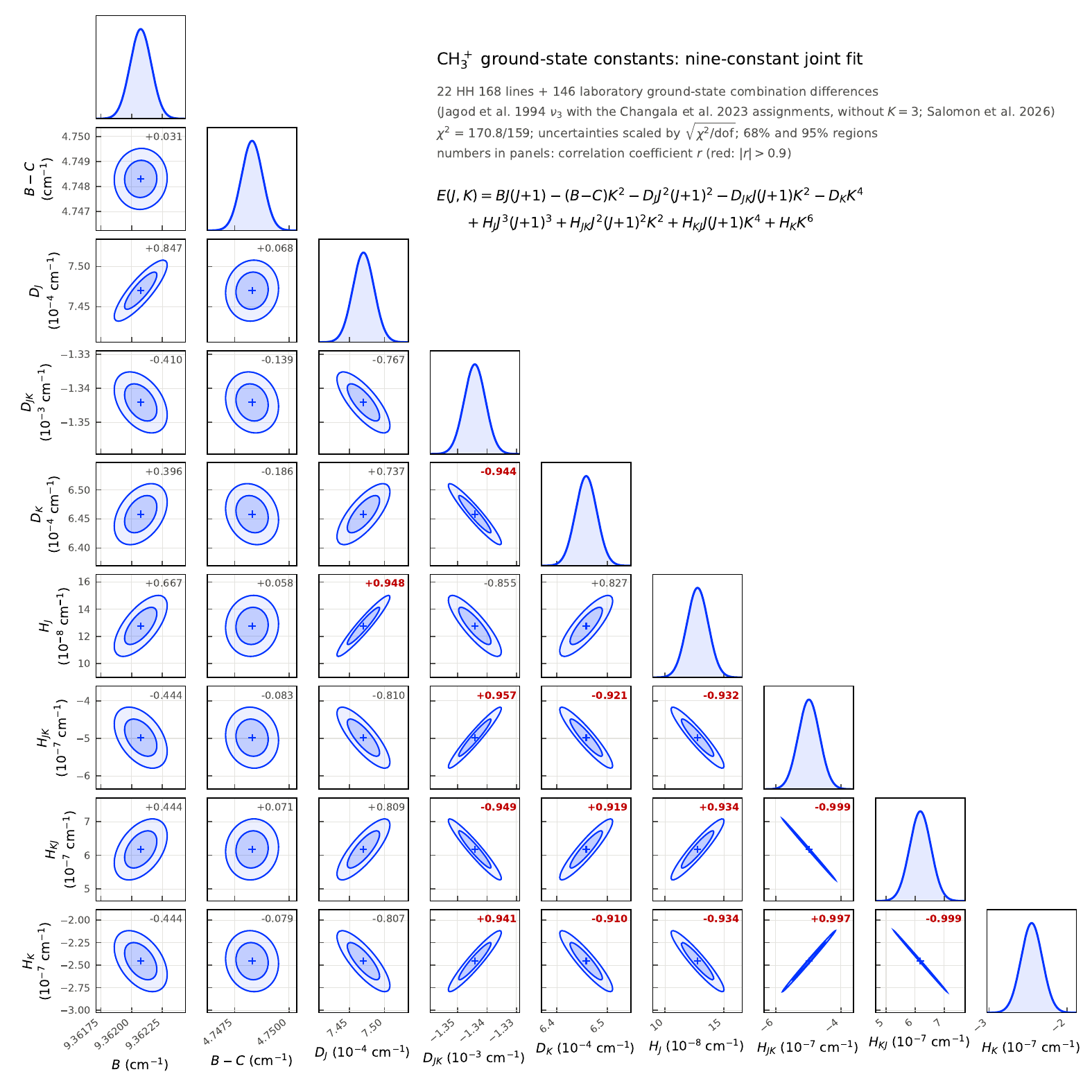}
\caption{The nine ground-state constants of CH$_3^+$ from the joint fit of the 22 HH 168 lines and the laboratory combination
differences (Appendix~\ref{app:joint}; Table~\ref{tab:constants}): marginal distributions (diagonal) and 68\% and 95\% regions. The number in each panel is the correlation coefficient (red where $|r| > 0.9$).
The axis ranges of the $K$-dependent constants are much smaller than in Figure~\ref{fig:corner}.}\label{fig:cornerjoint}
\end{figure*}

The $\Delta J = 0$ lines fix only the energy differences between levels of the same $J$. To obtain the level energies, we fitted
the 22 HH 168 wavenumbers together with laboratory ground-state combination differences, i.e., differences between pairs of infrared
transitions that share an upper level, which do not depend on any model of the vibrationally excited states. We formed \rv{143} such
differences from the $\nu_3$ lines measured by \citet{Jagod1994}, with the assignments \rv{used in the fit of} \citet{Changala2023} and an uncertainty of
0.0035\,cm$^{-1}$ per line, and 3 from the $\nu_2$/$\nu_4$ lines of \citet{Salomon2026}, with 0.001\,cm$^{-1}$ per line, after removing 9
differences whose residuals in a fit to the laboratory data alone exceed 3.5 times the rms residual\rv{, and the 18 differences that involve $K = 3$ levels}.\footnote{\hsize=\textwidth\rv{These levels are shifted by the off-diagonal sextic term $h_3$, which is not included in Equation~(\ref{eq:energy}) and couples states whose signed projections $k$ of the rotational angular momentum on the symmetry axis differ by 6. Here, $K$ is $|k|$, and each $K = 3$ level is a superposition of the $k = +3$ and $k = -3$ states, which $h_3$ couples directly; only the A$_2''$ superposition is allowed by the nuclear-spin statistics of CH$_3^+$, and $h_3$ shifts its energy by $(-1)^J h_3\,x(x-2)(x-6)$, with $x = J(J+1)$. If instead, the 18 combination differences for $K = 3$ levels are kept in the fit, and this shift is added to the energies of the $K = 3$ levels given by Equation~(\ref{eq:energy}) with $h_3$ as a tenth free constant, the fit gives $h_3 = (-5.6 \pm 1.0)\times10^{-9}$\,cm$^{-1}$, and none of the other constants change by more than $0.4\,\sigma$; $h_3$ does not measurably affect the HH 168 lines, which involve $K \geq 17$.}} They connect levels of the same $K$ with
$J \leq 14$ and $K \leq 13$, \rv{so the $J$ dependence of the energies of the observed levels ($J = 21$--36), and hence $E_{\rm u}$ in Table~\ref{tab:lines}, comes from extending Equation~(\ref{eq:energy}) beyond the $J$ range of the laboratory data}. All nine constants of the ground-state energy,
\begin{equation}
\begin{split}
E(J,K) = {} & Bx - (B-C)K^2 - D_J x^2 - D_{JK}\,xK^2 - D_K K^4 \\
& + H_J x^3 + H_{JK}\,x^2K^2 + H_{KJ}\,xK^4 + H_K K^6,
\end{split}
\label{eq:energy}
\end{equation}
with $x = J(J+1)$, were varied. The fit gives $\chi^2 = \rv{171}$ for \rv{159} degrees of freedom, and we scale the uncertainties by
the square root of the reduced $\chi^2$ \rv{(1.07), i.e., by 1.04}. The rms residuals are \rv{0.0051}\,cm$^{-1}$ for the differences from \citet{Jagod1994}, \rv{0.0006}\,cm$^{-1}$ for
those from \citet{Salomon2026} and \rv{0.028}\,cm$^{-1}$ for the HH 168 lines, commensurate with their uncertainties (the rms residual of each set is \rv{0.5--1.0} times its uncertainty). Table~\ref{tab:constants} lists the constants, and
Figure~\ref{fig:cornerjoint} shows all nine constants and their correlations; the three mixed sextic terms are almost completely correlated ($|r| \geq \rv{0.997}$). All four sextic terms are required: fixing any one of them at zero
raises $\chi^2$ by \rv{214--349}. The $K$-dependent constants agree with those derived from the HH 168 lines alone
(Section~\ref{sec:constants}; last column of Table~\ref{tab:constants}) to within $0.2\,\sigma$. \gr{These constants, and in particular their uncertainties, apply to Equation~(\ref{eq:energy}), which ends with the sextic terms. Adding any one of the $K$-dependent octic terms, proportional to $x^3K^2$, $x^2K^4$, $xK^6$ or $K^8$, does not improve the fit significantly ($\Delta\chi^2 \leq 0.8$), but changes $B - C$ by up to 0.0013\,cm$^{-1}$ and raises its uncertainty from 0.0005 to 0.0017\,cm$^{-1}$; the value of \citet{Salomon2026} remains excluded in all these fits ($\Delta\chi^2 \geq 126$).}

\begin{deluxetable*}{lcc}[ht]
\tablecaption{Ground-state constants of CH$_3^+$ (cm$^{-1}$)\label{tab:constants}}
\tablehead{\colhead{Constant} & \colhead{Joint fit} & \colhead{HH 168 alone}}
\startdata
$B$ & \rv{$9.362074(87)$} & \nodata \\
$C$\tablenotemark{a} & \rv{$4.61377(50)$} & \nodata \\
$B - C$ & \rv{$4.74830(49)$} & \rv{$4.74735(477)$} \\
$D_J/10^{-4}$ & \rv{$7.4700(153)$} & \nodata \\
$D_{JK}/10^{-3}$ & \rv{$-1.34414(362)$} & \rv{$-1.32556(17690)$} \\
$D_K/10^{-4}$ & \rv{$6.4582(211)$} & \rv{$6.3642(9579)$} \\
$H_J/10^{-8}$ & \rv{$12.7639(9051)$} & \nodata \\
$H_{JK}/10^{-7}$ & \rv{$-4.98069(32687)$} & \rv{$-4.1410(132276)$} \\
$H_{KJ}/10^{-7}$ & \rv{$6.17636(36594)$} & \rv{$5.3128(145271)$} \\
$H_K/10^{-7}$ & \rv{$-2.45498(13622)$} & \rv{$-2.15864(530896)$} \\
\enddata
\tablecomments{Joint fit: 22 HH 168 lines and \rv{146} laboratory ground-state combination differences (Appendix~\ref{app:joint}).
HH 168 alone: fit of the 22 HH 168 wavenumbers with Equation~(\ref{eq:nu}) (Section~\ref{sec:constants}); its uncertainties are not scaled (reduced $\chi^2 = 1.14$). \rv{The numbers in parentheses are the $1\,\sigma$ uncertainties in units of the last digit quoted.} \gr{The uncertainties are marginal ones, i.e., they include the effect of the correlations between the constants, and they apply to the expansion of the energy truncated at the sextic terms (Section~\ref{sec:constants}; Appendix~\ref{app:joint}). Because the constants are strongly correlated, they must be used as a set, and they are therefore listed to more digits than their uncertainties would suggest:} as listed, they reproduce the fitted positions of all $\Delta J = 0$, $\Delta K = 3$ transitions with $J \leq 40$ to within 0.003\,cm$^{-1}$, whereas rounding \gr{each of them} to two significant digits of \gr{its uncertainty} would shift these positions by up to \rv{1.2}\,cm$^{-1}$ (joint fit) and 30\,cm$^{-1}$ (HH 168 alone).}
\tablenotetext{a}{Derived from $B$ and $B - C$.}
\end{deluxetable*}

\clearpage
\twocolumngrid
\bibliographystyle{aasjournal}
\bibliography{refs}

\end{document}